\documentclass[twocolumn]{aastex63}

\makeatletter
\let\tablenum\@undefined
\makeatother

\usepackage{amsmath}     % 数学公式（必须添加，处理数学符号）
\usepackage{siunitx}     % 单位和数字格式化（强烈推荐）

\DeclareSIUnit\angstrom{\text{\AA}}   % 加在 siunitx 加载之后
\shorttitle{Are CL-AGNs Particular in Evolution Stage?}
\shortauthors{Jin et al.}
\begin{document}

\title{Are ``Changing-look'' Active Galactic Nuclei Special in the Coevolution of 
Supermassive Black Holes and their Hosts? III. Statistics of a Large Sample}

\correspondingauthor{S. Jin \& J. Wang}
\email{jinshuang@bao.ac.cn, wj@nao.cas.cn}

\author{S. Jin}
\affiliation{Guangxi Key Laboratory for Relativistic Astrophysics, School of Physical Science and Technology, Guangxi University, Nanning 530004,
People's Republic of China}
\affiliation{National Astronomical Observatories, Chinese Academy of Sciences, Beijing 100101, People's Republic of China}
\affiliation{School of Astronomy and Space Science, University of Chinese Academy of Sciences, Beijing, People's Republic of China}

\author{J. Wang}
\affiliation{National Astronomical Observatories, Chinese Academy of Sciences, Beijing 100101, People's Republic of China}

\author{Zhu-Heng Yao}
\affiliation{National Astronomical Observatories, Chinese Academy of Sciences, Beijing 100101, People's Republic of China}

\author{D. W. Xu}
\affiliation{National Astronomical Observatories, Chinese Academy of Sciences, Beijing 100101, People's Republic of China}

\author{J. Y. Wei}
\affiliation{National Astronomical Observatories, Chinese Academy of Sciences, Beijing 100101, People's Republic of China}
\affiliation{School of Astronomy and Space Science, University of Chinese Academy of Sciences, Beijing, People's Republic of China}

%\collaboration{1}{(AAS Journals Data Scientists collaboration)}

%\nocollaboration{1}




\begin{abstract} 

The attractive ``changing-look'' (CL) phenomenon in active galactic nuclei (AGNs),
characterized by spectral-type transitions within years to decades, is still poorly
understood at present. It remains an open issue whether CL-AGNs are special in their host galaxies compared with non-CL-AGNs, mainly due to the limited sample size. To address this issue, we compiled a sample of 153 local CL-AGNs from the literature. For these objects, we used their turn-off spectra to measure starlight emission, after removing the underlying AGN's continuum by different methods. Based on this largest sample to date, and by reinforcing and confirming our previous results, subsequent spectral analysis
reveals that the CL-AGNs tend to be associated with circumnuclear
stellar populations with intermediate age, as suggested by a concentration of the widely used 4000\AA\ break
Lick index of $D_n(4000) = 1.4$--$1.8$. After examining several potential selection effects on the CL-AGNs, the associated special
stellar populations imply an evolutionary role of CL-AGNs, in which CL-AGNs are
likely in a key transitional phase where the central supermassive black holes shift
from a gas-rich, steadily accreting ``feast'' mode to a gas-depleted, unstable ``famine''
mode.

\end{abstract}


\section{Introduction} \label{sec:intro}

Active galactic nuclei (AGNs) are observationally classified into Type-1 and Type-2 based on the width of their permitted emission lines (e.g., Balmer lines). The spectra of Type-1 AGNs exhibit both broad 
(BELs; $\mathrm{FWHM\sim1,000-20,000\ km\ s^{-1}}$) and narrow 
($\mathrm{FWHM\sim500\ km\ s^{-1}}$) emission lines,
whereas the spectra of Type-2 AGNs show narrow lines only. This observational dichotomy is elegantly explained by the AGN's unified model, which posits that both types are intrinsically the same object. The observed spectral difference arises primarily from the orientation of a circumnuclear dusty torus with respect to our 
line-of-sight, based on the hidden BELs in some Type-2 AGNs revealed by spectropolarimetry  \citep[see][for a review]{Antonucci1993}.
Nevertheless, the discovery of some Type-2 AGNs lacking BELs intrinsically
%-- potentially due to an insufficient accretion rate -- 
implies that the orientation is not the sole factor determining the AGN's 
spectral types \citep[e.g.,][]{Shi2010, Bianchi2012, Pons2014}.
The changing-look (CL) phenomenon is an interesting behavior of AGN's variability, 
displaying spectral transitions between type 1, intermediate type, and type 2 within a timescale of years to decades owing to the temporary appearance or disappearance of the BELs  \citep{LaMassa15,Komossa2023,Komossa2024}. 
%In just a few years, the number of the discovered CL-AGNs has grown dramatically. 
To date, $\sim$1000 CL-AGNs have been confirmed by multi-epoch spectroscopy thanks to the modern large spectroscopic surveys \citep{MacLeod2019,Sheng2017,Guo2025a,Yang2025,Zeltyn2024}.

While its physical origin remains incompletely understood, the CL phenomenon is believed 
to be caused by the variation in the accretion rate of a supermassive black hole \citep[SMBH; e.g.,][]{Yang2018, MacLeod2019, Feng2021, Liu2022, Guo2024, Kang2024, Ma2025}\footnote{Alternative scenarios of CL phenomenon include: an accelerating outflow (e.g., \citealt{Shapovalova2010}), a variation of the obscuration (e.g., \citealt{Elitzur2012}), a tidal torque on the mini-disk of each SMBH in a close binary of SMBHs with a high eccentricity 
(\citealt{Wang2020}), and a tidal disruption event (TDE) of SMBH
(e.g., \citealt{Merloni2015, Blanchard2017, Padmanabhan2021, Wang2024, Komossa2024})}. 
One possibility is that a decrease (increase) in the accretion rate
causes the broad-line region (BLR) to disappear (or appear) in the BLR disk-wind model
(e.g., \citealt{Elitzur2014}). 
However, the short timescales observed in the CL phenomenon pose a severe challenge to the standard 
Shakura–Sunyaev disk (SSD) model (see \citet{Shakura1973}; i.e., the ``viscosity crisis''; \citet{Lawrence2018} and references therein).
In the framework of the SSD model, the viscous timescale in the outer disk region
is predicted to be an order of centuries. 
In order to address this crisis, a couple of revisions to the SSD model have been proposed
by invoking mechanisms such as the thermal instability within the accretion disk (e.g., \citealt{Husemann2016}), the influence of magnetic fields (e.g., \citealt{Dexter2019,Feng2021,Cao2023}), and a transition to an inner thin disk from a collapsed
advection-dominated accretion flow (\citealt{Li2025}).

Moreover, CL-AGNs offer a rare opportunity to investigate the co-evolution of AGNs and their host galaxies (e.g., \citealt{Heckman2014}) from their ``turn-off'' state, as the 
direct study of host galaxy properties is often challenging in typical AGNs, in which 
the continuum is usually overwhelmed by the luminous AGN's emission.
However, the properties of the host galaxies of CL-AGNs remain in debate at present.
On the one hand, some studies suggest that CL-AGN hosts are similar to those of non-CL-AGNs (e.g., \citealt{Zeltyn2026}). On the other hand, particular stellar populations are 
proposed for CL-AGNs by a couple of other studies (e.g., \citealt{Dodd2021} ).
By focusing on a sample of local ``partially obscured'' AGNs whose continuum is dominated by the starlight component, \citet{Wang2023} proposed that CL-AGNs tend to be associated with 
intermediate-age circumnuclear stellar populations, which implies a specific 
evolutionary phase for CL-AGNs, i.e., a transition from ``feast'' to ``famine'' SMBH fueling as 
suggested in \citet{Kauffmann2009}. This conclusion has recently been reinforced by expanding the sample to three
CL narrow-line Seyfert 1 galaxies with less massive SMBHs
(\citet{Wang2026} and references therein).

The debate on the properties of host galaxies of CL-AGNs depends on the sample and methodology adopted.
A systematical investigation on the properties of the host galaxies of CL-AGNs is performed to 
address the debate in this study by compiling a large sample of ``turn-off'' spectra of CL-AGNs, 
irrespective of their ``turn-on'' spectral types.
By following the methods used in our previous studies, the spectral analysis on this 
enlarged and more representative sample enables us to confirm the intermediate-age stellar populations
associated with CL-AGNs, and to reinforce the hypothesis of the evolutionary role of CL-AGNs.

This paper is organized as follows. Section 2 describes the sample compilation and selection. 
The spectral analysis is given in Section 3. Section 4 shows the subsequent statistical analysis 
and results. Implications on the evolutionary role of CL-AGNs are presented in Section 5.  
A $\Lambda$CDM cosmological model with parameters H$_0=70\,\mathrm{km\,s^{-1}\,Mpc^{-1}}$, $\Omega_{\mathrm{m}}=0.3$, and $\Omega_\Lambda=0.7$ is adopted throughout the paper.

\section{Sample Compilation and Selection} \label{sec:style}

At the beginning, a large sample of 963 identified CL-AGNs is compiled from literature 
(e.g., \citealt{Graham2020,Yang2025,Guo2024,Guo2025a}). 
A subsample is then extracted from it to ensure 
reliable host galaxy stellar population analysis by using the following criteria: 

\begin{enumerate}
\item All objects must have publicly available low-state spectra in the Sloan Digital Sky Survey Data Release 16 catalog (SDSS DR16; \citealt{Ahumada2020}), which provides us uniform wavelength coverage from \SIrange{3800}{9200}{\angstrom} at a spectral resolution of $R \sim \numrange{1500}{2500}$.
This criterion reduces the sample from 963 to 741 CL-AGNs.

\item The redshift is required to be $z < 0.38$, which ensures that the H$\alpha$ emission line 
and the key absorption features (e.g., the \SI{4000}{\angstrom} break, Balmer jump, and H$\delta$ line)
sensitive to
stellar population analysis fall within the wavelength range of individual SDSS spectrum.
This leaves 343 objects after excluding 398 sources.

\item A median signal-to-noise ratio (S/N) per pixel greater than 7.5 across the full wavelength
range is required for each of the low-state SDSS spectra to avoid unreliable modeling of the stellar absorption features.
This further removes 80 objects, yielding 263 CL-AGNs.

\item The continuum, especially the one redward of the Balmer limit, of the low-state spectra is dominated by a starlight component by requiring the directly measured Lick index $\mathrm{D_n(4000)}>1$ (see Eq.~3 for the 
definition). In addition, we perform a visual inspection of the 
\ion{Ca}{2}$\lambda\lambda3934, 3968$ absorption lines to ensure that these features are not severely contaminated by AGN emission or noise.
This last step excludes 110 objects, resulting in a final sample of 153 CL-AGNs.
\end{enumerate}

The process of sample selection is summarized as follows: 963 $\rightarrow$ 741 (SDSS DR16 coverage) $\rightarrow$ 343 ($z < 0.38$) $\rightarrow$ 263 (S/N $> 7.5$) $\rightarrow$ 153 (D$_n$(4000) $> 1$ + visual inspection).

\begin{figure}[ht!]
\centering
\plotone{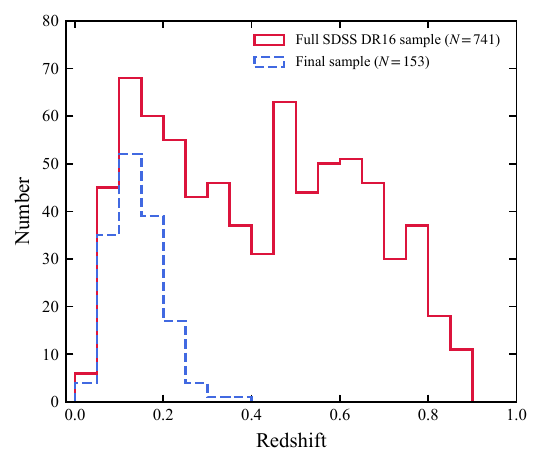}
\caption{Redshift distribution of the CL-AGN samples compiled in this study. 
The SDSS DR16 parent sample ($N=741$) is shown in red, and the final sample used for subsequent spectral and statistical analysis ($N=153$) is shown in blue.}
\label{fig:histz} 
\end{figure}

After the above selection, there are in total 153 CL-AGNs fulfilling the above criteria.
The redshift distribution of the final sample, compared with that of the parent sample, 
is presented in Figure~\ref{fig:histz}. Ranging from 0.018 to 0.384, the mean redshift of the 
final sample is 0.128.

\section{Spectral Analysis}

For each of the 153 CL-AGNs in the final sample selected above, its low-state 
SDSS spectrum is at first corrected for Galactic extinction by using the extinction curve from 
\citet{Cardelli1989} and the extinction value $E(B-V)$ extracted from the dust map 
provided by \citet{Schlafly2011}. The redshift from the SDSS pipelines is then used 
to transform the observed spectrum into the rest frame.

\subsection{Continuum Modeling}

The continuum of each rest-frame spectrum is modeled by two independent
methods, both employing the Penalized Pixel-Fitting (\textsc{ppxf}) technique
(\citealt{Cappellari2004,Cappellari2017}) with the Indo-U.S. stellar spectral
library (\citealt{Valdes2004}) as the templates of the starlight component.

The two methods differ in the treatment of the underlying AGN power-law
continuum of $f_\lambda\propto\lambda^{-\beta}$: Method~1 fixes its slope to the typical value of the composite spectrum of quasars
(\citealt{Vanden2001}) and anchors its normalization to the observed broad
H$\alpha$ flux, whereas Method~2 adopts the normalization as a free parameter in the three cases with fixed slopes.
%and explores three values of the slope.}

Method~1 (M1): We model the continuum of each rest-frame spectrum by a
linear combination of a starlight component and the underlying AGN power-law
continuum of $f_\lambda\propto\lambda^{-\beta}$, along with an intrinsic
extinction, using the \textsc{ppxf} method. The application of \textsc{ppxf}
is detailed in \citet{Kong2018,Jin2023}, in which the IDL \textsc{mpfit}
package (\citealt{Markwardt2009}) was used to determine the best-fit
parameters through $\chi^2$ minimization in the wavelength range
\SIrange{3800}{7500}{\angstrom} using the nonlinear Levenberg--Marquardt
algorithm. In the continuum modeling, the wavelength ranges occupied by the following strong emission lines are masked, each with a half-width of
1500~km~s$^{-1}$ (i.e., a total width of 3000~km~s$^{-1}$):
[\ion{O}{2}]$\lambda$3727, [\ion{Ne}{3}]$\lambda$3869, H$\gamma$,
[\ion{O}{3}]$\lambda$4363, \ion{He}{2}$\lambda$4686, H$\beta$,
[\ion{O}{3}]$\lambda\lambda$4959, 5007, [\ion{N}{2}]$\lambda\lambda$6548,
6583, H$\alpha$, and [\ion{S}{2}]$\lambda\lambda$6716, 6731. In addition to
these strong emission lines, the \ion{Mg}{1}b$\lambda\lambda$5167, 5173, 5184
triplet is also masked, since it may have systematic effects due to
[Mg/Fe] enhancement. 

The strength of the underlying AGN's continuum is determined in advance from
the observed broad H$\alpha$ line flux by following the method adopted in
\citet{Wang2015}. Specifically, we have
$f_{5100}=10^{-3}\delta f_{\mathrm{H\alpha}}$, where $f_{5100}$ is the
specific flux of the AGN's continuum at 5100~\AA, and $f_{\mathrm{H\alpha}}$
the line flux of broad H$\alpha$. $\delta$ is a factor accounting for the
effect of the intrinsic extinction, estimated from the modeled narrow-line
ratio of $\mathrm{H}\alpha/\mathrm{H}\beta$ by assuming the Balmer decrement
of 3.1 for the standard case B recombination and the Galactic extinction law
with $R_V=3.1$ (\citealt{Cardelli1989}). Both the value of
$f_{\mathrm{H\alpha}}$ and the line ratio of
$\mathrm{H}\alpha/\mathrm{H}\beta$ for each individual spectrum are estimated from the line-profile modeling described below.

Note that not all objects in our sample
exhibit a detectable broad H$\alpha$ component in the low state. For these
sources the AGN power-law continuum is taken to be negligible, and the
low-state spectrum is modeled by the starlight component alone.

%------------------ 原文----------------------
%Method~2 (M2): \textcolor{red}{Instead of a pre-determined underlying 
%AGN's power-law continuum in M1, the observed continuum can be alternatively 
%modeled by a linear combination of a power-law component of $f_\lambda \propto \lambda^{-\beta}$ and the Indo-U.S. stellar spectral library, along with the 
%intrinsic extinction by the \textsc{ppxf} method. 
%Taking into account the range of the slope of quasar continua \citep{Vanden2001},
%the value of $\beta$ is fixed to be 1.5, 1.7 and 2.0 in the fitting. }
%To \textcolor{red}{address} the degeneracy between hot stellar populations
%and the AGN's power-law, the O- and B-type stars are excluded from the %template
%library. The relative weights of the stellar and AGN's components are
%determined self-consistently \textcolor{red}{by a $\chi^2$ minimization in the
%wavelength ranges identical to those of Method~1.}
%----------------- 蓝色是改写的----------------------
Method~2 (M2): Instead of the AGN power-law spectrum
fixed by the broad H$\alpha$ flux in M1, we combine the power-law component
of $f_\lambda\propto\lambda^{-\beta}$ with the stellar templates and model
them by the \textsc{ppxf} method, in which the power-law normalization is
fitted as a free parameter. Taking into account the range of the slope of
quasar continua \citep{Vanden2001}, we repeat the fitting for three values of
$\beta$, namely 1.5, 1.7, and 2.0. To address the degeneracy between the hot
stellar populations and the AGN power law, we exclude the O- and B-type
stars from the template library. The relative weights of the stellar and AGN
components are determined self-consistently by a $\chi^2$ minimization in the
wavelength ranges identical to those of Method~1. Table~\ref{tab:methods} summarizes the differences between the two continuum-fitting methods adopted in this work.

As an example, the continuum modeling for both methods is illustrated in the top panel of Figure~\ref{fig:ppxf} for the low-state spectrum of
SDSS~J163159.33+002123.7.

\begin{table*}
\centering
\caption{Summary of the differences between the two continuum-fitting
methods adopted in this work.}
\begin{tabular}{lcc}
\hline\hline
 & Method 1 & Method 2 \\
\hline
AGN continuum & determined a priori and subtracted afterwards
 & fitted simultaneously with the stellar templates \\
Stellar templates & full Indo-U.S. library
 & O- and B-type stars excluded \\
Power-law slope $\beta$ & fixed at 1.7
 & explored in three runs: 1.5, 1.7, 2.0 \\
Continuum normalization & fixed by the broad-H$\alpha$ flux
 & free parameter \\
\hline\hline
\end{tabular}
\raggedright
\tablecomments{The Method~2 values used in the statistical analysis correspond to $\beta=1.7$.}
\label{tab:methods}
\end{table*}

\subsection{Line-profile Modelings}

\begin{figure*}[ht!]
\centering
\plotone{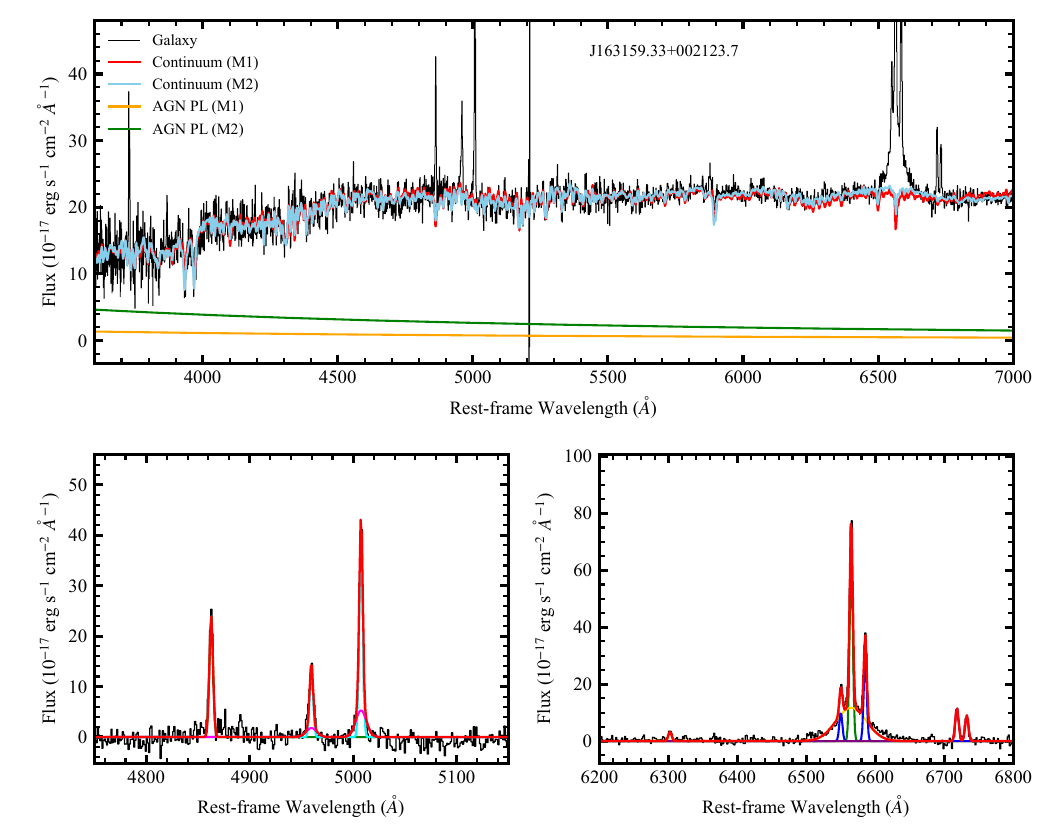}
\caption{Top panel: Spectral decomposition of the low-state spectrum of 
SDSS~J163159.33+002123.7. The black curve shows the original spectrum in the 
rest frame. The stellar continua derived from Method~1 and Method~2 are overplotted in red and light blue, respectively. The AGN power-law continua from the two methods are shown in yellow (Method~1) and green (Method~2). Bottom panels: Emission-line profile fitting with a set of Gaussian functions for the H$\beta$ (left) and H$\alpha$ (right) regions. In both panels, the observed emission-line spectrum is plotted in black and the best-fit total profiles in red. In the left panel, each line of the [\ion{O}{3}]$\lambda\lambda$4959, 5007 doublet is modeled with narrow and broad components, shown in blue and pink, respectively, while the H$\beta$ line is fitted with a single Gaussian. In the right panel, the H$\alpha$ emission is decomposed into narrow and broad components, shown in green and yellow, respectively. Each of the [\ion{N}{2}]$\lambda\lambda$6548, 6583 doublet is fitted with a single narrow Gaussian (blue). The [\ion{O}{1}]$\lambda$6300 line and each line of the [\ion{S}{2}]$\lambda\lambda$6716, 6731 doublet are modeled with a single Gaussian component.} 
\label{fig:ppxf} 
\end{figure*}

With the modeled starlight component based on M1\footnote{The difference in the isolated emission lines in both H$\alpha$ and H$\beta$ regions, resulted from the adopted different continuum modeling methods, has no evident effect on 
the subsequent statistical analysis. }, the emission-line profiles in both H$\alpha$ and H$\beta$ regions
are reproduced for each of the low-state spectra by a linear combination of a set of Gaussian functions.
The line ratios of the [\ion{O}{3}]$\lambda\lambda$4959, 5007 and [\ion{N}{2}]$\lambda\lambda$6548, 6583
doublets are predefined to be their theoretical
value of 1:3. In addition to the narrow peak, a blueshifted and broad component is required to 
properly model the profiles of the [\ion{O}{3}] doublets (e.g., \citealt{Boroson2005,Zhang2013,Harrison2014,Woo2017,Jin2023}).
The line profile modeling is shown in the lower two panels of Figure \ref{fig:ppxf}, in which a weak broad H$\alpha$ component is necessary for reproducing the observed low-state spectrum adequately, although the H$\beta$ line profile can be well fitted by a narrow component.

\begin{longrotatetable}
\begin{deluxetable*}{ccccccccccccc}
\tablecaption{Results of Spectral Analysis of the ``Turn-off'' Spectra of the CL-AGN\label{chartable}}
\tabletypesize{\footnotesize}
\setlength{\tabcolsep}{4pt}
\tablehead{
\colhead{SDSS ID} &
\colhead{$z$} &
\colhead{$F([\mathrm{O\,III}]\,\lambda5007)$} &
\colhead{$F(\mathrm{H\beta})$} &
\colhead{$F(\mathrm{H\alpha_{\mathrm{b}}})$} &
\colhead{FWHM(H$\alpha_{\mathrm{b}}$)} &
\colhead{$\log(M_{\mathrm{BH}}/M_\odot)$} &
\colhead{$\log \lambda_{\mathrm{Edd,on}}$} &
\colhead{$\log \lambda_{\mathrm{Edd,off}}$} &
\multicolumn{2}{c}{Method 1} &
\multicolumn{2}{c}{Method 2} \\
\colhead{} & \colhead{} &
\multicolumn{3}{c}{$(10^{-17}~\mathrm{erg~s^{-1}~cm^{-2}})$} &
\colhead{($\mathrm{km~s^{-1}}$)} &
\colhead{} & \colhead{} & \colhead{} &
\colhead{$D_{\mathrm{n}}(4000)$} & \colhead{H$\delta_{\mathrm{A}}$} &
\colhead{$D_{\mathrm{n}}(4000)$} & \colhead{H$\delta_{\mathrm{A}}$} \\
\colhead{} & \colhead{} & \colhead{} & \colhead{} & \colhead{} & \colhead{} &
\colhead{} & \colhead{} & \colhead{} &
\colhead{} & \colhead{(\AA)} & \colhead{} & \colhead{(\AA)} \\
}
\colnumbers
\startdata
J001345.67+292129.5 & 0.1 & $540.64\pm5.27$ & $37.98\pm9.12$ & $328.93\pm19.61$ & $4096\pm314$ & $7.25^{a}$ & $-1.69$ & $-2.06$ & 1.86 & -2.68 & 2.14 & -4.33 \\
J004730.34+154149.4 & 0.03 & $210.21\pm9.39$ & $80.68\pm7.25$ & $662.27\pm56.92$ & $4652\pm521$ & $7.07^{b}$ & $-1.65$ & $-2.49$ & 1.89 & -1.73 & 1.99 & -2.71 \\
J010747.92+242848.7 & 0.16 & $94.5\pm3.82$ & $47.31\pm11.81$ & \nodata & \nodata & $8.37^{b}$ & $-1.86$ & \nodata & 1.40 & 3.60 & 1.49 & 3.50 \\
J011059.31+002601.0 & 0.02 & $542.22\pm8.72$ & $210.43\pm5.04$ & $1451.78\pm110.79$ & $7029\pm170$ & $7.09^{b}$ & $-1.56$ & $-2.59$ & 1.55 & -0.48 & 1.83 & -0.26 \\
J013242.03+150114.7 & 0.17 & $90.12\pm3.19$ & $17.3\pm2.74$ & $1153.9\pm31.26$ & $9524\pm373$ & $8.15^{b}$ & $-1.67$ & $-2.02$ & 1.57 & -1.95 & 1.62 & -2.75 \\
\enddata
\tablecomments{ Column definitions: (1) SDSS object ID; (2) redshift; (3)--(5) emission-line fluxes in units of $10^{-17}~\mathrm{erg~s^{-1}~cm^{-2}}$; (6) FWHM of broad H$\alpha$ component; (7) black-hole mass; (8)--(9) Eddington ratios, $\log\lambda_{\mathrm{Edd,on}}$ and $\log\lambda_{\mathrm{Edd,off}}$, computed from the broad H$\alpha$ luminosity and the black-hole mass in column~(7); the turn-off values use the broad H$\alpha$ flux in column~(5), while the turn-on values use the broad H$\alpha$ luminosities reported in the discovery papers; both are computed with Eq.~(2); (10)--(11) 4000~\AA\ break strength and H$\delta_{\mathrm{A}}$ absorption index derived with Method~1; (12)--(13) the same indices derived with Method~2. \\ Superscripts in column~(7) indicate the source of the black-hole mass: $a$ from \citet{Guo2025a}, $b$ from \citet{Yang2025}, $c$ from \citet{Panda2024}, $d$ from \citet{Wang2023}, $e$ from \citet{Wang2024}, $f$ from \citet{Green2022}. \\ This table is available in its entirety in machine-readable form. }

\end{deluxetable*}
\end{longrotatetable}

\section{ANALYSIS AND RESULTS}

We calculate the ``low-state'' Eddington ratio 
$L_{\mathrm{bol}}/L_{\mathrm{Edd}}$ following the prescription of 
\citet{Netzer2013},
\begin{equation}
L_{\mathrm{Edd}} = 1.5 \times 10^{38} \, (M_{\mathrm{BH}} / M_\odot) \, 
\mathrm{erg\,s^{-1}},
\end{equation}
where the black hole mass $M_{\mathrm{BH}}$ is compiled from the 
literature (e.g., \citealt{Guo2025a, Yang2025}). The values of 
$M_{\mathrm{BH}}$ are tabulated in Column~(7) of Table~\ref{chartable}.

The bolometric luminosity $L_{\mathrm{bol}}$ is estimated from the 
intrinsic broad H$\alpha$ luminosity $L_{\mathrm{H}\alpha}$ through the 
calibration of \citet{Greene2005},
\begin{equation}
\lambda L_\lambda(5100~\text{\AA}) = 2.4 \times 10^{43} 
\left( \frac{L_{\mathrm{H}\alpha}}{10^{42}~\mathrm{erg\,s^{-1}}} 
\right)^{0.86} \mathrm{erg\,s^{-1}},
\end{equation}
and the commonly adopted bolometric correction of 
$L_{\mathrm{bol}} = 9\lambda L_\lambda(5100~\text{\AA})$ 
\citep[e.g.,][]{Kaspi2000}. The intrinsic extinction is corrected in the 
calculation of $L_{\mathrm{H}\alpha}$, being determined from the 
narrow-line ratio of $\mathrm{H}\alpha/\mathrm{H}\beta$ following the 
method described in Section~3.2. The estimated 
$L_{\mathrm{bol}}/L_{\mathrm{Edd}}$ is listed in Column~(9) of 
Table~\ref{chartable} for each of the CL-AGNs in our final sample.

%as obtained in Section 3.2. First, the monochromatic luminosity at \SI{5100}{\angstrom} was derived via the (Greene2005) relation:
%\begin{equation}
%L_{5100} = 1.15 \times 10^{42} \left( \frac{L_{\mathrm{H}\alpha}}{10^{42}%~\mathrm{erg\,s^{-1}}} \right)^{0.86} \mathrm{erg\,s^{-1}\,\AA^{-1}}
%\end{equation}
%which was then converted to the bolometric luminosity using a common bolometric correction (Kaspi et al. 2000): $L_{\mathrm{bol}} = 9 \times L_{5100}$. 

\subsection{Stellar Population of the Hosts}

The Lick indices $D_{\rm n}(4000)$ and $\mathrm{H\delta_A}$ are measured from the modeled
starlight component in individual spectra. Both indices are widely used as 
age indicators for stellar populations within a few Gyr after a starburst, 
even though they are sensitive to metallicity in very old stellar systems 
(e.g., \citealt{Kauffmann2003,Heckman2004,Kewley2006,Kauffmann2009,Wild2010}).

The index of $D_{\rm n}(4000)$ is defined as (\citealt{Bruzual1983,Balogh1999}):
\begin{equation}
D_{\rm n}(4000)=\frac{\int_{4000}^{4100}f_\lambda \lambda^{2}\,d\lambda}
{\int_{3850}^{3950}f_\lambda \lambda^{2}\,d\lambda}\, ,
\end{equation}
with the $\lambda^{2}$ weighting corresponding to the conventional
$F_\nu$ definition of the 4000~\AA\ break index.

The index H$\delta_{\mathrm A}$ is defined by \citet{Worthey1997}:
\begin{equation}
   \mathrm{H\delta_A}=(4122.25-4083.50)\bigg(1-\frac{F_I}{F_c}\bigg)~\text{\AA}\, ,
\end{equation}
where $F_I$ is the flux within the feature bandpass 
4083.50--4122.25~\AA, and $F_c$ is the flux of the pseudocontinuum 
evaluated in the two adjacent regions: blue 4041.60--4079.75~\AA\ and 
red 4128.50--4161.00~\AA. Columns~(10) and~(11) of 
Table~\ref{chartable} tabulate the measured values of $D_n(4000)$ and 
H$\delta_{\mathrm A}$ based on M1, respectively. 
The corresponding values based on M2, which are used for subsequent 
statistical analysis, are listed in 
Columns~(12) and~(13) for the case of $\beta =1.7$.
The AGN's continuum slope has actually negligible effect on the resulting $D_n(4000)$ 
and H$\delta_{\mathrm A}$, which leads to a change of $<0.005$ and $<0.02$\AA\ for 
the median $D_n(4000)$ and H$\delta_{\mathrm A}$ when $\beta$ is increased from 1.5 to 2.0.

The typical
$1\sigma$ uncertainties are found to be $\sim0.03$ in $D_n(4000)$ and
$\sim0.8$~\AA\ in H$\delta_{\mathrm{A}}$ for M1, and $\sim0.04$ and
$\sim0.9$~\AA\ for M2. The statistical uncertainties of both indices
were quantified
through 100 Monte Carlo realizations for the two methods, 
in which the spectra were perturbed
by their flux errors and the fits repeated.

\subsection{Statistics}
\subsubsection{SMBH Accretion of CL-AGNs}

\begin{figure*}
\centering
\plotone{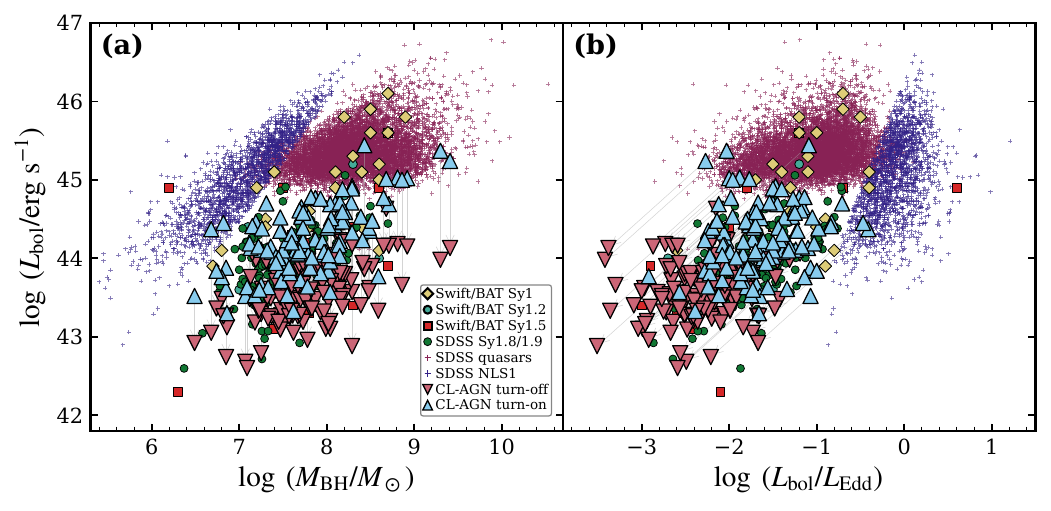}
\caption{Distributions of the 153 CL-AGNs in this study on the $L_{\rm bol}$--$M_{\rm BH}$ (left panel) and $L_{\rm bol}$--$L_{\rm bol}/L_{\rm Edd}$ (right panel) diagrams. For each CL-AGN, both the ``turn-on'' (filled light blue upward triangles) and ``turn-off'' (filled pink downward triangles) states are shown in the same panel, with thin arrows connecting the two states of the same object. The comparison samples are described as follows.Dark red crosses: quasars with $z<0.5$ taken from the value-added SDSS DR7
quasar catalog of Shen et al. (2011);
dark blue crosses: the SDSS DR3 Narrow-line Seyfert~1 galaxy catalog compiled by
Zhou et al. (2006);green filled circles: the SDSS Sy1.8/1.9 galaxies studied by Wang (2015).The Swift/BAT AGN sample of Winter et al. (2012) is shown by yellow diamonds,
blue-green circles, and red squares for Seyfert~1, 1.2, and 1.5 galaxies, respectively.}
\label{fig:lbol}
\end{figure*}

Figure~\ref{fig:lbol} presents the distributions of the 153 CL-AGNs in this study on the $L_{\mathrm{bol}}$--$M_{\mathrm{BH}}$ (left panel) and $L_{\mathrm{bol}}$--$L_{\mathrm{bol}}/L_{\mathrm{Edd}}$ (right panel) diagrams. For each CL-AGN, both the ``turn-on'' (filled light blue triangles) and ``turn-off'' (filled pink triangles) states are shown, with thin lines connecting the two states of the same object. The broad H$\alpha$ luminosities at the ``turn-on'' state are compiled from the literature, and $L_{\mathrm{bol}}$ and $L_{\mathrm{bol}}/L_{\mathrm{Edd}}$ are computed following the same procedure as for the low state. For the ``turn-off'' state, $L_{\mathrm{bol}}$ is derived from the low-state spectrum in this work.

 For comparison, several reference samples are shown with different symbols and colours. They are: (1) the SDSS DR7 quasars with $z<0.5$ from \citet{Shen2011}; (2) the SDSS DR3 narrow-line Seyfert~1 galaxies (NLS1s) from \citet{Zhou2006}; (3) the Swift/BAT AGN sample studied by \citet{Winter2012}; (4) the SDSS intermediate-type Seyfert galaxies studied by \citet{Wang2015}.

As shown in the figure, the distribution of the CL-AGNs in the current sample is typically consistent with 
the previous claims that CL-AGNs tend to be biased against high-$L_{\mathrm{bol}}/L_{\mathrm{Edd}}$ (e.g., \citealt{Yang2018,MacLeod2019,Wang2019,Wang2023,Guo2024,Zeltyn2024,Wang2026}). 
At their ``turn-on'' states, the mean and median 
$L_{\mathrm{bol}}/L_{\mathrm{Edd}}$ are calculated to be 0.035 and 0.019, respectively, for the current sample. Among the 153 sources in 
the sample, only $\sim$ 5\% (7 objects) have
$L_{\mathrm{bol}}/L_{\mathrm{Edd}} > 0.1$.

\subsubsection{Host Galaxies of CL-AGNs}

\begin{figure*}
\centering
\plotone{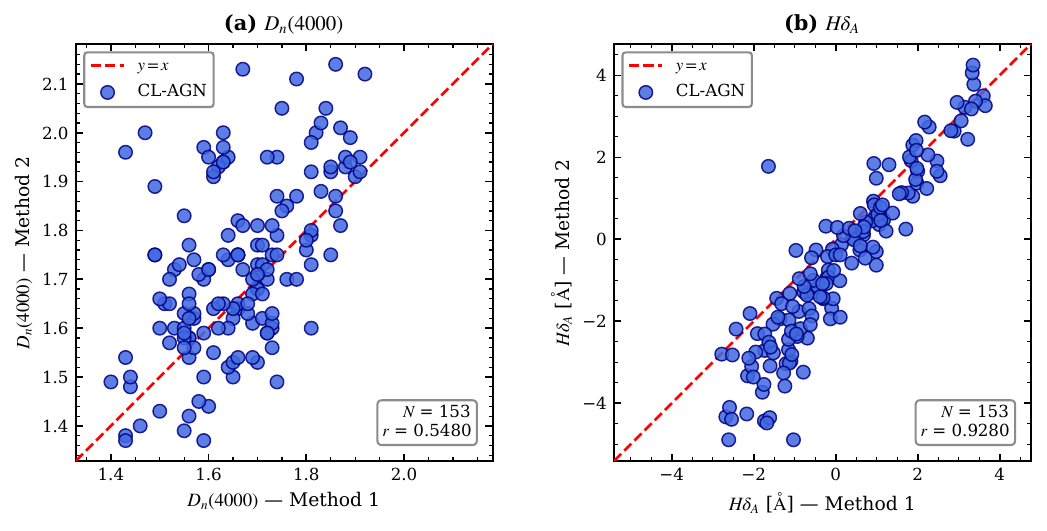}
\caption{\it Left: \rm Comparison of the $D_n(4000)$ measurements between
Method~1 (horizontal axis) and Method~2 (vertical axis). The CL-AGN hosts
are shown by the blue circles. The red dashed line marks the one-to-one
relation. \it Right: \rm Same as the left panel, but
for $H\delta_A$.}
\label{fig:newfig4}
\end{figure*}

Figure~\ref{fig:newfig4} compares the $D_n(4000)$ and H$\delta_\mathrm{A}$ 
values derived from the two continuum-removing methods. One can see significant correlations
between the values obtained from the two methods for both indices,
although there is actually an enhancement (a reduction) for the $D_n(4000)$ 
(H$\delta_\mathrm{A}$) values 
measured by the M2 at the large $D_n(4000)$ (small H$\delta_\mathrm{A}$) end. 
The Spearman rank-order test returns correlation coefficients of
$\rho = 0.55$ and $\rho = 0.93$, both with $p < 10^{-11}$, for the $D_n(4000)$ and
H$\delta_\mathrm{A}$, respectively. 

To avoid the possible systematics caused by the AGN properties,
each CL-AGN is matched to a subsample of Seyfert~2 galaxies in the
four-dimensional space of $z$, [\ion{O}{3}] $\lambda$5007 luminosity $L_{\mathrm{[OIII]}}$,
$M_{\mathrm{BH}}$ and $\lambda_{\mathrm{Edd}}=L_{\mathrm{bol}}/L_{\mathrm{Edd}}$.
The subsample with 50 entries is randomly extracted from the SDSS DR4 MPA/JHU value-added Seyfert~2 galaxies 
catalog (e.g.,\citealt{Kauffmann2003,Heckman2006})
within a predefined maximum standardized distance $R$.
By scaling each of the four
quantities by the corresponding standard deviation determined from the CL-AGN sample, the standardized distance between each CL-AGN and its matched Seyfert~2 galaxy is 
calculated as 
\begin{equation}
    d_{ij} = \sqrt{\sum_k\bigg(\frac{x_{i,k}-x_{j,k}}{\sigma_k}\bigg)^2}
\end{equation}
where the subscripts $i$ and $j$ denote the CL-AGN and Seyfert~2 galaxy, respectively.
The sum is over the four parameters used in the matching, i.e.,  $k\in \{z,\log L_{\mathrm{[OIII]}}, \log M_{\mathrm{BH}}, \lambda_{\mathrm{Edd}}\}$. 
$\sigma_k$ is the standard deviation assessed from the CL-AGN sample: $\sigma_k = \sqrt{\frac{1}{N}\sum_{i=1}^{i=N}(x_{i,k}-\overline{x}_k)^2}$, where $\overline{x}_k$ is the mean of the CL-AGN sample.

The value of $R=2.0$ is adopted in the matching after taking into account 
a balance between the matched value ranges and sample size. There are, in fact, at least 
100 Seyfert~2 galaxy neighbors with $d<R$ for each of the CL-AGNs. 

For each Seyfert~2 galaxy, the velocity dispersion $\sigma$ is taken from the SDSS DR7 spectroscopic data, from which the $M_{\mathrm{BH}}$ is derived by
following the well-documneted $M$--$\sigma_\star$ relation of \citet{Kormendy2013}:
$\log(M_{\rm BH}/M_\odot)=8.49+4.38\log(\sigma/200\,{\rm km\,s^{-1}})$.
In the estimation of the value of $\lambda_{\mathrm{Edd}}$, the bolometric luminosity is calculated from the [\ion{O}{3}] $\lambda$5007
luminosity following \citet{Heckman2004}, i.e., $\log L_{\rm bol}=3.54+\log L_{\rm[O\,III]}$.

\begin{figure*}
\centering
\plotone{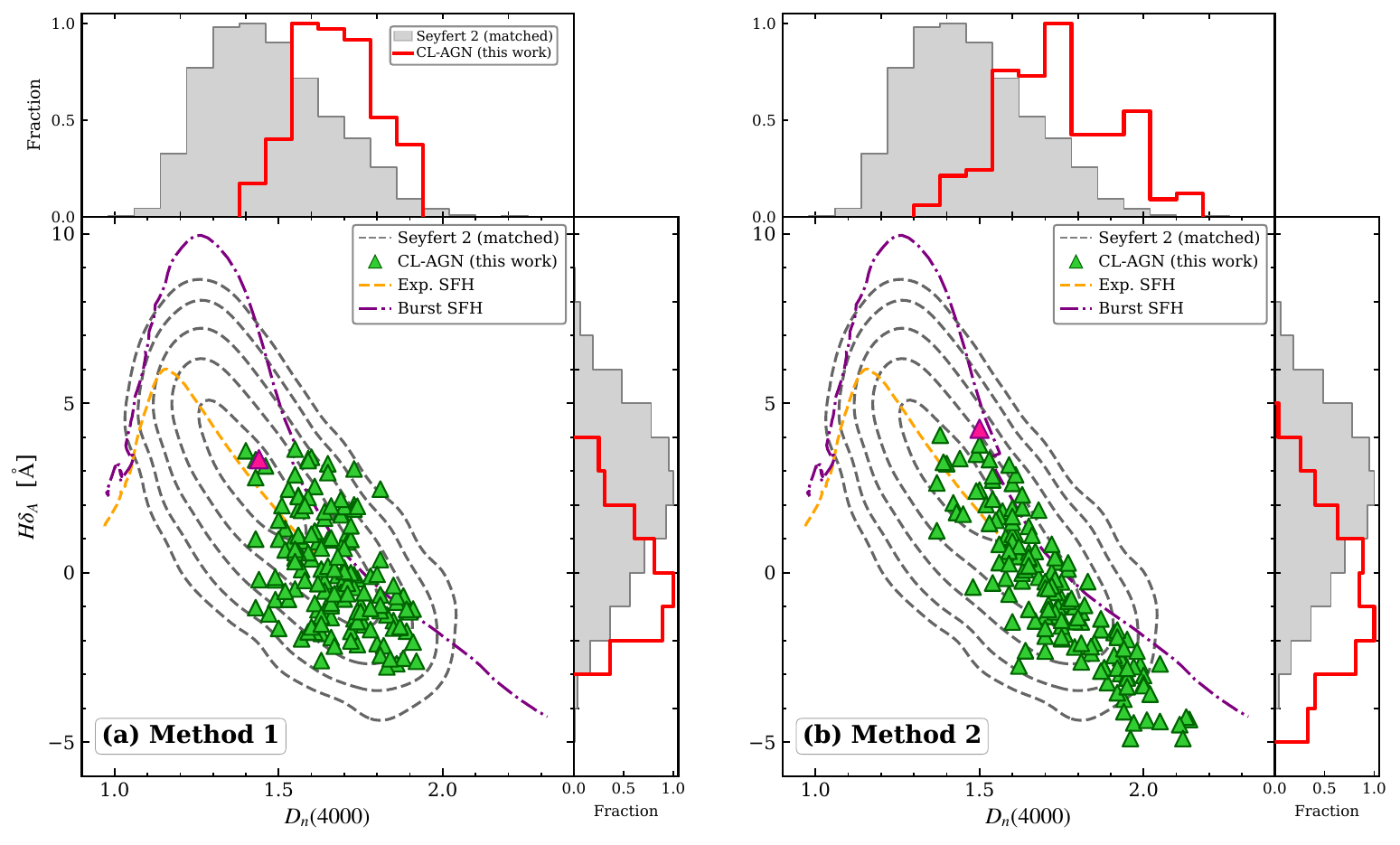}
\caption{Panels (a) and (b) show the results for Methods~1 and~2, respectively for one Monte-Carlo iteration: $D_n(4000)$ versus $H\delta_A$. The CL-AGN hosts are shown by the green triangles; the rose triangle marks the single source excluded from the matched comparison. The underlying density contours (gray dashed lines) show the distribution of 7,600 Seyfert~2 galaxies matched in redshift, [O III] $\lambda5007$ luminosity, black hole mass, and Eddington ratio, drawn from the MPA/JHU value-added catalog \citep{Kauffmann2003,Heckman2006}. The yellow dashed line indicates the stellar population evolution track of an exponentially declining star formation history model, and the purple dash-dotted line a single-burst model. The upper (right) subpanels compare the $D_n(4000)$ ($H\delta_A$) distributions of the CL-AGNs (red solid step histograms) with those of the matched Seyfert~2 galaxies (gray shaded histograms); both are peak-normalized to unit maximum.
}
\label{fig:newfig5}
\end{figure*}

\begin{figure}
\centering
\plotone{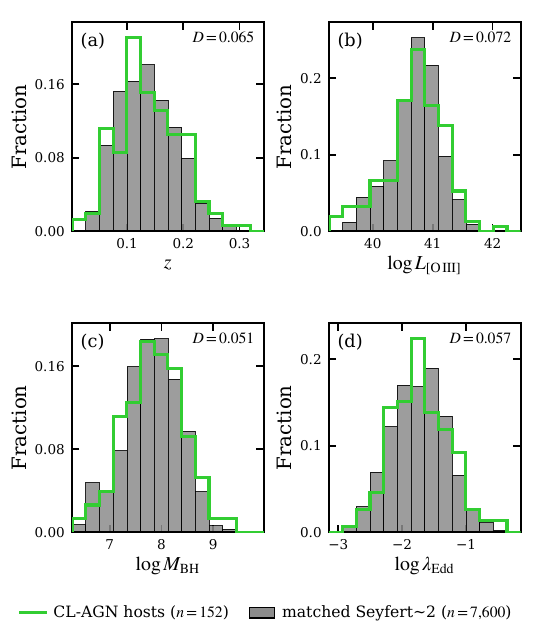}
\caption{Distributions of the four parameters used in the four-dimensional
matching for the CL-AGN hosts (green step histograms) and the matched
Seyfert~2 galaxies (gray shaded histograms), for one Monte-Carlo realization.
The K--S $D$ statistic is shown in the upper right corner of each panel.}
\label{fig:matchdist}
\end{figure}

A Monte-Carlo simulation are performed with 200 random iterations for 152 CL-AGNs\footnote{SDSS\,J211838.12+005640.7 
is excluded from the subsequent statistical tests because of its high redshift ($z=0.38$); only three Seyfert~2 galaxies lie within the matching radius.}.
In each iteration, the distributions of both $D_{\mathrm{n}}4000$ and 
$\mathrm{H\delta_A}$ are compared between the 152 CL-AGNs and the matched 
Seyfert 2 galaxies sample 
by one-dimensional Kolmogorov--Smirnov (K-S) tests and a two-dimensional energy-distance test. As an example, Figure~\ref{fig:newfig5} shows the $D_{\mathrm{n}}(4000) -
\mathrm{H\delta_A}$ plot for one iteration. The corresponding results of the 
statistical tests are tabulated in Table~\ref{tab:dnstats}. A well match in all the four matching parameters
can be learned from Figure~\ref{fig:matchdist}, which compares 
the distributions of the four parameters between the CL-AGN hosts and the matched Seyfert~2 galaxies for one iteration. 

%are well balanced in all four matching parameters
%(K--S $D=0.065$, 0.072, 0.051 and 0.057, respectively), confirming that the
%comparison sample is representative.

As shown by the plot and table,
our current study reinforces and confirms the previous
claims that CL-AGNs tend to be associated with an intermediate-age stellar population, which is independent of the two continuum-fitting methods. On the one hand, the one-dimensional Kolmogorov--Smirnov (K-S)
tests show that the CL-AGNs and the matched Seyfert~2 galaxies are drawn from
different parent samples, with the discrepancy highly significant for both
continuum-fitting methods, i.e., $p=2.3\times10^{-41}$ for $D_n(4000)$ in Method~1
and $p=8\times10^{-44}$ in Method~2, and $p\lesssim10^{-27}$ for
$\mathrm{H\delta_A}$ in both cases. On the other hand, while the matched
Seyfert~2 galaxies show a median $D_n(4000)$ of 1.45, the CL-AGN hosts are
shifted to higher values (median 1.66 for Method~1 and 1.72 for Method~2);
correspondingly, the standard deviations of CL-AGNs, obtained by both methods,
are smaller than that of the Seyfert~2 galaxies, although the difference is
marginal for Method~2. Specifically, the hosts of CL-AGNs tend to concentrate in $1.4 \le D_n(4000) \le 1.8$, the regime corresponding to a 1--5~Gyr intermediate-age stellar population as predicted by both the single-stellar-population evolutionary models and models with an exponentially declining star-formation rate.

\begin{figure}
\plotone{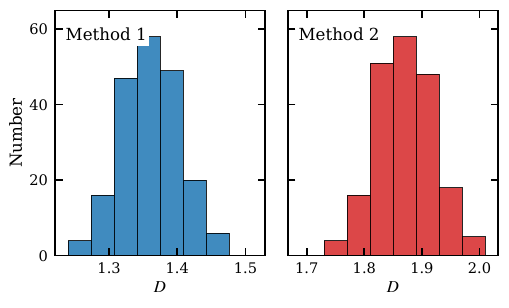}
\caption{Distributions of the two-sample energy-distance 
resulting from a Monte-Carlo simulation with 200 experiments.
The two panels correspond to the two methods of removing the underlying AGN's continuum adopted in this study.  }
\label{fig:matchp}
\end{figure}

The robust of the above results can be learned from Figure~\ref{fig:matchp} that displays the narrow distributions of the simulated two-dimensional energy distances for the two continuum removing methods, and from the permutation $p$-value
reaching its resolution limit ($p < 1/501 = 0.002$) in every realization.

\begin{table*}
\caption{Comparison of $D_n(4000)$ and $\mathrm{H\delta_A}$ between the
CL-AGN hosts and the four-dimensional matched comparison sample of
Seyfert~2 galaxies for one Monte-Carlo iteration}.
%\tiny
\begin{tabular}{lccc}
\hline
\hline
Statistic & \multicolumn{2}{c}{CL-AGN} & Seyfert~2 galaxy\tablenotemark{a}  \\
& Method 1 & Method 2 & \\
(1) & (2) & (3) & (4) \\
\hline
Total number & \multicolumn{2}{c}{152} & 7{,}600 \\
\hline
\multicolumn{4}{c}{$D_n(4000)$} \\
\hline
Median              & 1.66 & 1.72 & 1.45 \\
Standard deviation  & 0.12 & 0.18 & 0.19 \\
Range               & 1.40--1.92 & 1.37--2.14 & 1.00--2.47 \\
Fraction~(\%)\tablenotemark{b} & 82.9 & 65.8 & 55.2 \\
K-S test\tablenotemark{c} & $D=0.54$ & $D=0.56$ & \nodata \\
& $p=2.3\times10^{-41}$ & $p=8\times10^{-44}$ & \nodata \\
\hline
\multicolumn{4}{c}{$\mathrm{H\delta_A}$} \\
\hline
Median (\AA)              & $-0.15$ & $-0.69$ & $+2.36$ \\
Standard deviation (\AA)  & 1.61 & 2.10 & 2.30 \\
Range (\AA)               & $-2.78$--$3.65$ & $-4.89$--$4.06$ & $-5.00$--$8.57$ \\
K-S test\tablenotemark{c}   & $D=0.44$ & $D=0.49$ & \nodata \\
& $p=2.9\times10^{-27}$ & $p=3.5\times10^{-33}$ & \nodata \\
\hline
\multicolumn{4}{c}{Two-dimensional test} \\
\hline
Energy distance\tablenotemark{d} & 1.40 & 1.91 & \nodata \\
& $p=0.002$ & $p=0.002$ & \nodata \\
\hline
\end{tabular}
\tablenotetext{a}{The comparison sample of Seyfert~2 galaxies is built by a random match with the CL-AGNs in four-dimensional space of $(z,\ \log L_{\rm[O\,III]},\ \log M_{\rm BH},\ \log\lambda_{\rm Edd})$. See main text for the details. }
\tablenotetext{b}{The fraction of objects associated with intermediate-old stellar populations with $1.4 \le D_n(4000) \le 1.8$.}
\tablenotetext{c}{One-dimensional Kolmogorov--Smirnov test of each CL-AGN distribution (Method~1 and Method~2) against the four-dimensional matched Seyfert~2 sample.}
\tablenotetext{d}{Two-sample energy-distance test \citep{Szekely2013} in the standardized $D_n(4000)$--$\mathrm{H\delta_A}$ plane, where $D^{2}=2\mathbb{E}|X-Y|-\mathbb{E}|X-X'|-\mathbb{E}|Y-Y'|$ and $|X-Y|$ is the Manhattan distance. The control sample was subsampled to 2{,}500 galaxies, and 500 permutations were performed.}
\label{tab:dnstats}
\end{table*}

\subsection{$L_{\mathrm{bol}}/L_{\mathrm{Edd}}-D_n(4000)$ Sequence of CL-AGNs}

\begin{figure*}
\centering
\plotone{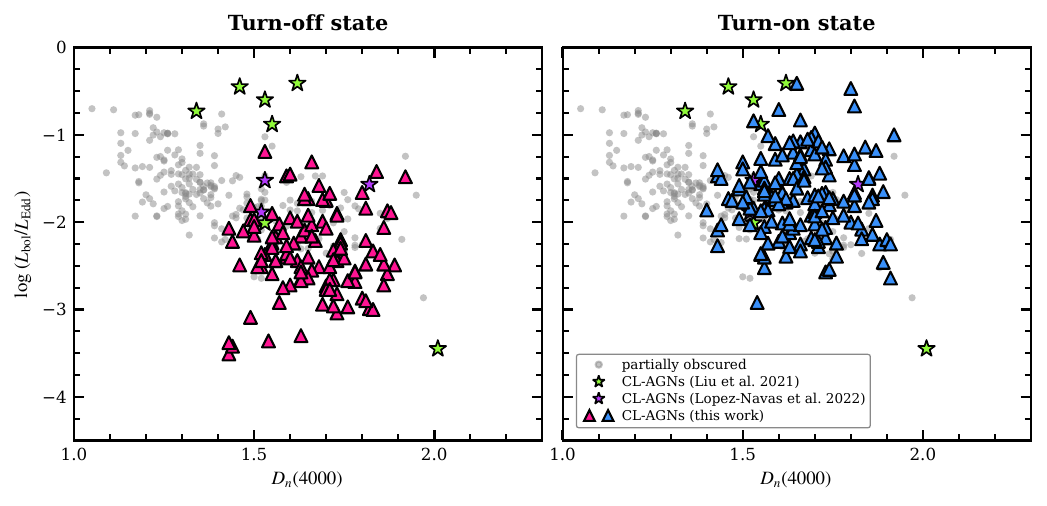}
\caption{$L_{\mathrm{bol}}/L_{\mathrm{Edd}}$ plotted against $D_n(4000)$. The CL-AGNs examined in this study are shown by the magenta and blue filled triangles for their turn-off (left panel) and turn-on (right panel) states, respectively. In both panels, the green and purple stars show the CL-AGNs (in the ``turn-on'' state) from \citet{Liu2021} and \citet{Lopez2022}, respectively, and the gray dots denote the ``partially obscured'' AGNs studied in \citet{Wang2015} for comparison.}
\label{fig:ledd}
\end{figure*}

Following \citet{Wang2023}, we mark the 153 CL-AGNs in the
$L_{\mathrm{bol}}/L_{\mathrm{Edd}}$--$D_n(4000)$ sequence in
Figure~\ref{fig:ledd} for both their ``turn-off'' (left panel) and
``turn-on'' (right panel) states. In local obscured and ``partially
obscured'' AGNs, $L_{\mathrm{bol}}/L_{\mathrm{Edd}}$ (or
$L_{\mathrm{[OIII]}}/L_{\mathrm{Edd}}$, where
$L_{\mathrm{[OIII]}}$ is the [\ion{O}{3}] line luminosity) is found
to decrease with the age of the stellar population traced by
$D_n(4000)$, suggesting a coevolution between SMBH growth and the
host galaxy in which it resides (e.g., \citealt{Kewley2006, Wang2006,
Wang2008, Wang2010, Wang2013, Wang2015}). Although the CL-AGNs tend
to concentrate in the middle region of the sequence owing to their
$D_n(4000)$ values, the sequence is blurred by the large
$L_{\mathrm{bol}}/L_{\mathrm{Edd}}$ range of the CL-AGNs.
Specifically, compared with the ``partially obscured'' AGNs studied
in \citet{Wang2015} (the small gray dots in Figure~\ref{fig:ledd}),
a fraction of the CL-AGNs have higher $L_{\mathrm{bol}}/L_{\mathrm{Edd}}$
in the ``turn-on'' state. This discrepancy is possibly caused by the
orientation effect, in which the obscuration by the torus suppresses
the observed AGN luminosity of the ``partially obscured'' AGNs. In
contrast, the $L_{\mathrm{bol}}/L_{\mathrm{Edd}}$ of the ``turn-off''
state is understandably shifted toward lower values because of the
variation in accretion rate (see Section~\ref{sec:intro}). The
blurring in $L_{\mathrm{bol}}/L_{\mathrm{Edd}}$ thus suggests that
both orientation and variability effects need to be taken into
account in understanding the nature of AGNs (e.g.,
\citealt{Panda2024}).

\section{Discussion}

A large sample of CL-AGNs is compiled in this study to examine the evolutionary role of CL-AGNs in the coevolution of SMBHs and the host galaxies they reside in.
By focusing on the associated circumnuclear starlight emission, the spectral analysis on 
the ``turn-off'' spectra of a total of 153 CL-AGNs enables us to reinforce our previous claim 
that CL-AGNs tend to be associated with intermediately-old stellar populations. 

\subsection{Selection Effect in the Measured Stellar Population?}

Our conclusion of the association with intermediately-old stellar populations is actually based on 
the local CL-AGNs whose ``turn-off'' spectra are dominated by a starlight component at their blue end, i.e., the directly measured $D_n(4000) > 1$. This requirement is more easily
satisfied for the local less-luminous CL-AGNs typically with a less massive SMBH, in which a less significant 
decrease of AGN's accretion rate could result in a turn-off spectrum dominated by the underlying starlight. However,
a much more significant decrease in accretion rate is required for 
luminous CL-AGNs, such as the rare CL narrow-line Seyfert 1 galaxies (e.g., \citealt{Xu2024}; \citealt{Wang2026nls1} and references therein).

\begin{figure}
\plotone{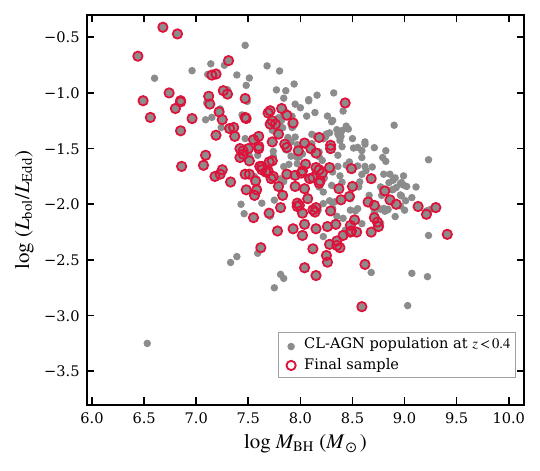}
\caption{Bright-state $L_{\rm bol}/L_{\rm Edd}$ versus $M_{\rm BH}$.
Filled circles: the CL-AGN population at $z<0.4$ (351 objects with both
parameters available). Open circles: the final sample of 153 CL-AGNs.}
\label{fig:vsall}
\end{figure}

Figure~\ref{fig:vsall} quantifies this bias by comparing the final CL-AGN sample used in 
this study with the whole CL-AGN population ($z<0.4$) in the $L_{\rm bol}/L_{\rm Edd}-M_{\rm BH}$ diagram, 
in which only the ``turn-on'' state is considered in the comparison. The aforementioned bias of the CL-AGNs in the final sample is shown by a two-dimensional energy-distance test in the $M_{\rm BH}$--$\lambda_{\rm Edd}$ plane, i.e., an energy distance of $0.085$ after standardization and $p=5\times10^{-4}$ from 2000 permutations (\citealt{Szekely2013}).

\subsection{Central Engine of CL-AGNs}

There are many studies suggesting that the existence of BLR depends on the activity of central engine 
(e.g., \citealt{Wang2020,Wang2022,Wang2023}), 
which provides us a way to understand the (dis)appearance of the broad-line emission in the CL phenomenon. 
For instance, \citet{Shen2025}, through a comprehensive analysis of 203 low-$z$ CL-AGNs, established a robust positive 
correlation between the broad H$\beta$/[\ion{O}{3}] ratio and $L_{\mathrm{bol}}/L_{\mathrm{Edd}}$,
which suggests a dependence of the ionizing photon flux within the BLR on the activity of the central engine.
In the prototype CL-AGN Mrk~1018, the long-term monitor over a period of 45 years reveals a 
variation of $L_\mathrm{bol}/L_{\mathrm{Edd}}$ by a factor of 1000 during its spectral type transitions,
i.e., from $2.0\times10^{-5}$ up to a peak of 0.02 \citep{Lu2025}. 

Based on the disk-wind model in which the BLR is actually the inner part of clumpy disk wind, \citet{Elitzur2009} suggests that the disappearance of BLR occurs at a critical luminosity of 
$L\sim5\times10^{39} (M_{\mathrm{BH}}/10^7M_{\odot})^{2/3}\ \mathrm{erg\,s^{-1}}$ (i.e., $L_{\mathrm{bol}}/L_{\mathrm{Edd}}\sim10^{-6}$; \citealt{Elitzur2006}).
% 编辑建议删掉的两句话。
%There are in fact a few of the CL-AGNs whose ``turn-off'' states
%are quite close to the critical lines, although most of them are far above the lines.
%Such deviation from the critical lines could be understood since all the
%“turn-off”  $L_{\mathrm{bol}}/L_{\mathrm{Edd}}$ is actually estimated from the weakened broad H$\alpha$
%emission lines.
By calculating the disk-wind power deposited into the vertical outflow, \citet{Nicastro2000} alternatively 
reported a much higher critical value of $L_{\mathrm{bol}}/L_{\mathrm{Edd}}\sim(2-3)\times10^{-3}$ for 
(dis)appearance of the BLR for $M_{\mathrm{BH}}\sim10^{7-8}M_\odot$.

Besides the variation of accretion rate, CL phenomenon could be alternatively explained by 
change in the accretion flow state, in which CL phenomenon is resulted from a transition between a 
standard thin disk and radiatively inefficient accretion flow. On the observational ground, 
as an analogy to the accretion mode change in X-ray binaries,  
\citet{Ai2020} identified a V-shape relationship between $L_\mathrm{X}/L_{\mathrm{Edd}}$ 
and X-ray spectral slope (or hardness ratio) in a couple of CL-AGNs. Such scenario is recently 
reinforced by \citet{Jana2025} who found that the median $L_{\mathrm{bol}}/L_{\mathrm{Edd}}\sim0.01$ 
at which CL phenomenon occurs is consistent with the critical value for the hard-soft state transition 
in black hole X-ray binaries. Based on a large-sample ZTF light-curve analysis, \citet{WangHuimei2026} proposed 
that the accretion disks of CL-AGNs reside in a critical state, in which moderate fluctuations 
in accretion rate can lead to spectral changes.
On the theoretical ground, the calculation performed by \citet{Li2025} recently proposed that 
an inner thin disk could be produced from the
inner advection-dominated accretion flow (ADAF) through an condensation, although such mechanism can only
explain the “turn-on” CL phenomenon.

\subsection{Intermediate-aged Stellar Population in CL-AGNs}

In spite of the existence of debate, the current 
study reinforces that CL-AGNs are special in the associated circumnuclear stellar populations by a
large spectral sample. The reinforced intermediate-aged stellar populations of CL-AGNs coincides with 
the transition between the ``feast'' and ``famine'' SMBH fueling stages proposed by 
\citet{Kauffmann2009}. The ``feast'' stage is associated with a young circumnuclear
stellar population and significant star formation, which  
supports the ``feast'' fueling by a steady inward flow of cold gas.
As the young stellar population ages and the cold gas is consumed, 
the subsequent ``famine''  stage is dominated by an old stellar population that fuels the
SMBH by slow stellar winds generated by evolved stars or by inward mass transport triggered by either minor mergers or multiple collisions of cold gas clumps in the intergalactic medium (see reviews in \citealt{Heckman2014}). The transition between the two stages is identified at
$D_n(4000)\approx1.5$--$1.8$ in \citet{Kauffmann2009}, which agrees well with 
the $D_n(4000)$ range observed in the hosts of the CL-AGNs examined in the current study.

In addition to the direct measurement of the stellar population, the analysis on the host galaxy has 
pointed out that the CL-AGNs favor to reside in high-density pseudobulges 
located in the so-called ``green valley'' (\citealt{Dodd2021,Liu2021}), 
possibly representing a transitional phase between star forming and quenched galaxies.
\citet{Yang2025} recently suggested that CL-AGNs might represent an intermediate phase 
between active and inactive galaxies based on a study of the $M_{\mathrm{BH}}-M_{\star}$ relation.
By analyzing the characteristic CL timescale of a sample of repeating CL-AGNs, \citet{Wang2024}
proposed that the CL phenomenon is distinguished from traditional AGN variability, and 
is likely caused by a sudden change in the supply of circumnuclear gas during the transition between active
and passive SMBH fueling stages.

\begin{figure*}
\centering
\plotone{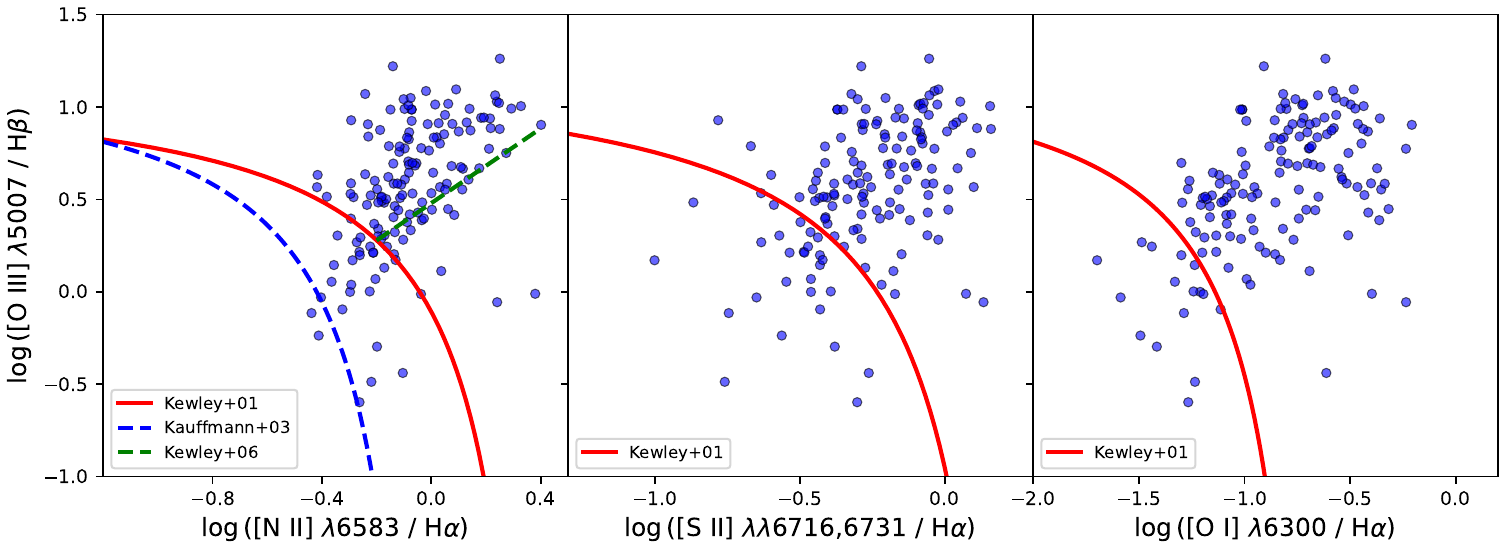}
\caption{Three BPT diagnostic diagrams for our CL-AGN sample. The solid lines in all three panels represent the theoretical demarcation between AGNs and star-forming galaxies proposed by \citet{Kewley2001}. In the left panel, the long-dashed line denotes the empirical classification boundary separating 
pure star-forming galaxies (\citealt{Kauffmannbpt2003}). The green dashed lines correspond to the division between Seyfert galaxies and low-ionization nuclear emission-line regions (LINERs) given by \citet{Kewley2006}.}
\label{fig:bpt}
\end{figure*}

\subsection{Narrow-line Region of CL-AGNs}

After modeling the narrow-line profiles in the starlight-subtracted ``turn-off'' spectra (see Section 3), 
the properties of the narrow-line region (NLR) are examined in Figure~\ref{fig:bpt} 
for the CL-AGNs studied in this paper by the three Baldwin--Phillips--Terlevich (BPT) diagrams 
(\citealt{Baldwin1981,Veilleux1987}).  
The BPT diagrams are powerful tools for determining the central power of narrow-emission line galaxies
by a set of narrow-line ratios. 

The figure shows that most CL-AGNs occupy the region of Seyfert galaxies in all the three BPT diagrams, 
and only
a small fraction can be classified as composite galaxies. Although there are two sources 
located in the star-forming region in the [\ion{O}{3}]/H$\beta$ versus [\ion{N}{2}]/H$\alpha$ diagram,
they are actually quite close to the empirical demarcation line separating pure star-forming galaxies \citep{Kauffmannbpt2003}. On the one hand, our study on the BPT diagrams of CL-AGNs is 
consistent with recent studies. By analyzing a sample of 561 CL-AGNs (including both turn-on and 
turn-off states), \citet{Guo2025a} revealed that the CL-AGNs are concentrated in the AGN region
in the [\ion{O}{3}]/H$\beta$ versus [\ion{N}{2}]/H$\alpha$ diagram. The CL-AGNs are found to be indistinguishable 
from the general AGN population in statistics. Based on the [\ion{O}{3}]/H$\beta$ versus [\ion{N}{2}]/H$\alpha$ diagram, \citet{Yang2025} similarly reported that 
the ``turn-off'' CL-AGNs are predominantly located in the AGN or composite regions, with only a small fraction entering the star-forming region. 
On the other hand, we argue that the predominant location in the AGN region agrees with our result 
concluded from the stellar population analysis, in which CL-AGNs are biased against 
young stellar population.

\section{Conclusions}

By requiring the presence of measurable starlight emission in the SDSS “turn-off” spectra, 
a large sample of 153 local CL-AGNs is compiled from literature in this study.
The spectral and subsequent statistical analysis on these “turn-off” spectra reinforces our previous claim that 
the host galaxies of the CL-AGNs exhibit a pronounced bias toward intermediate-age stellar populations, after examining several potential selection effects.
A fraction of 65.8\%  of the CL-AGNs are in fact associated with an intermediate 4000\,\AA\ break indices, i.e., $D_n(4000) = 1.4$--$1.8$,  well above the fraction of 55\% found for the matched Seyfert~2 galaxy comparison sample.

The bias against young stellar population is additionally confirmed by the rarity of 
composite galaxies in the CL-AGNs as suggested by the locations in the BPT diagrams. These results allow us to 
propose more confidently that CL-AGNs are not a random subset of AGNs but are preferentially found in host galaxies undergoing a specific transitional evolutionary phase. This phase likely marks the shift from a gas-rich (``feast'') to a gas-poor (``famine'') mode of supermassive black hole fueling.

\acknowledgments

The authors thank the anonymous referee for his/her careful review and helpful suggestions improving the manuscript. 
This study is supported by the National Natural Science Foundation of China under grants 12273054 and 12173009, and the Strategic Pioneer Program on Space Science, Chinese Academy of Sciences, grants XDA15052600 and XDA15016500.
J.W. is partially supported by  the National Key R\&D Program of
China (grant Nos. 2024YFA1611701 and 2024YFA1611700).
This study used the NASA/IPAC Extragalactic Database (NED), which is operated by the Jet Propulsion
Laboratory, California Institute of Technology.

\software{Penalized Pixel-Fitting (\textsc{ppxf})
(\citealt{Cappellari2004,Cappellari2017})}

\clearpage

\bibliography{mybib}
\bibliographystyle{aasjournal}

%\bibliography{sample63}{}
%\bibliographystyle{aasjournal}          

\end{document}